\documentclass[11pt,a4paper]{article}

\usepackage{float}
\usepackage[T1]{fontenc}
\usepackage[utf8]{inputenc} 
\usepackage{graphicx}
\usepackage{amsmath,amssymb}
\usepackage{cite}
\usepackage[colorlinks=true,linkcolor=blue,citecolor=blue,urlcolor=blue]{hyperref}
\usepackage{orcidlink}
\usepackage{QCDEX2026}
\usepackage{caption}

\begin{document}

\noindent\includegraphics[width=0.4\textwidth]{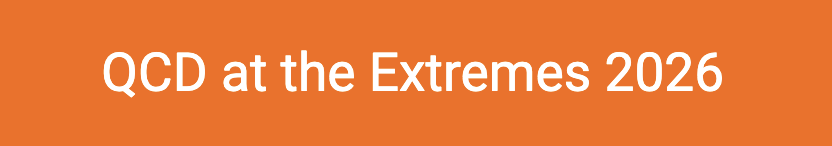}\par
\vspace{0.6em}
\begin{center}
  {\LARGE\bfseries Holographic QCD Running Coupling
Constant and Pion and Kaon Form Factors\par}
  \vspace{0.8em}
  {\large
    H\'ector Cancio$^{1,*}$\orcidlink{0009-0008-9981-013X}
    \quad and\quad Pere Masjuan$^{1}$\orcidlink{0000-0002-8276-413X}\par}
  \vspace{0.5em}
  {\small
    $^{1}$Grup de Física Teòrica, Departament de Física, Universitat Autònoma de Barcelona, Institut de Física
d’Altes Energies (IFAE) and The Barcelona Institute of Science and Technology (BIST), 08193 Bellaterra
(Barcelona), Spain\par}
  \vspace{0.35em}
  {\small $^{*}$Corresponding author: \href{mailto:author@example.org}{hcancio@ifae.es}\par}
  \vspace{0.35em}
  {\small\itshape refereed by the conveners of QCDEX2026\par}
\end{center}
\vspace{0.5em}

\begin{abstract}
We present a holographic approach to the low-energy behaviour of the strong coupling constant \(\alpha_s\), using a a Double Dilaton Soft Wall model incorporating large-\(N_c\) corrections. This framework provides a description of $\alpha_s$ that connects its infrared fixed-point behaviour with perturbative QCD at high energies through a smooth matching point. The proposed dilaton background also reproduces linear Regge trajectories and realistic decay constants for scalar, vector, and tensor meson families. As an application, we investigate the neutral and charged pion electromagnetic form factors, exploring their compatibility with both experimental data and the expected asymptotic behaviour. We extend this analysis to the charged kaon form factor, where the resulting description exhibits a behaviour comparable to that of the charged pion.
\end{abstract}


\section{Introduction}
The description of Quantum Chromodynamics (QCD) at low energies remains an open problem, particularly in the transition between its non-perturbative and perturbative regimes. In this context, holographic models inspired by the AdS/CFT correspondence \cite{Maldacena} have provided a useful phenomenological framework to investigate the low-energy properties of strong interactions. In particular, Hard Wall and Soft Wall models have been successfully employed to study hadron spectra, Regge trajectories, decay constants and electromagnetic form factors \cite{Erlich, DaRold, Karch}.

An important question is how to connect the non-perturbative regime of QCD with its perturbative description. Different holographic approaches have addressed the running of $\alpha_s$ \cite{Gursoy, Kiritsis, Brodsky}. In this work, we follow a different approach by relating the evolution of the holographic metric to the QCD running coupling through the Ricci Flow equation \cite{Friedan, Hamilton, Perelman, Jackson}. This framework leads to the Double Dilaton Soft Wall (DDSW) model, in which conformal and chiral symmetry breaking are incorporated through an appropiate dilaton background. We apply this running of $\alpha_s$ to meson electromagnetic form factors. In particular, we obtain the neutral and charged pion form factors at intermediate energies, where non-perturbative effects may still be important. We extend the analysis to the charged kaon form factor, proving that the same framework provides a consistent description of its behaviour and comparing the results with those obtained for the charged pion.

This letter is organized as follows. In Sec.(\ref{Double-Dilaton Soft Wall Model}) we introduce the framework to describe $\alpha_s$ and its running using holography, in Sec.(\ref{Results}) we despict it as the main result of our work, and we apply it in Sec.(\ref{Pion and Kaon Form Factors}) to pion and kaon form factors. Finally we present our conclusions in Sec.(\ref{Conclusion}).

\section{Double-Dilaton Soft Wall Model}
\label{Double-Dilaton Soft Wall Model}

In this section we follow our previous work \cite{CancioMasjuan}. We start from a five-dimensional AdS space-time, whose metric in conformal coordinates is given by
\begin{equation}
    ds^2 = \frac{R^2}{z^2}
    \left(dz^2+\eta_{\mu\nu}dx^\mu dx^\nu\right),
\end{equation}
where $R$ is the AdS radius and $z$ is the holographic coordinate. In the AdS/CFT correspondence, the AdS radius is related to the 't Hooft coupling $\lambda=g_{\mathrm{YM}}^2N_c$ through $R^2/\alpha'=\sqrt{\lambda}$. Therefore, using $\alpha_s=g_{\mathrm{YM}}^2/(4\pi)$, we obtain
\begin{equation}
    \alpha_s = \frac{R^4}{4\pi N_c\alpha'^2}.
\end{equation}
This relation suggests that a dependence of the AdS radius on the holographic coordinate can be associated with a running of $\alpha_s$. To describe this dependence, we relate the evolution of the metric tensor to the Ricci Flow equation \cite{Friedan, Hamilton, Perelman, Jackson},
\begin{equation}
    \frac{\partial g_{\mu\nu}}{\partial t}
    = 2g_{\mu\nu}-2R_{\mu\nu},
    \label{RicciFlow}
\end{equation}
where $t=\log\mu$, $\mu$ is the renormalization scale and $R_{\mu\nu}$ is the Ricci tensor. We identify the energy scale with the holographic coordinate through $\mu\sim 1/z$. In this way, the metric evolution can be related to the running of $\alpha_s$. In particular, in the presence of a dilaton field $\phi(z)$, the resulting coupling takes the form \cite{CancioMasjuan}
\begin{equation}
    \alpha_s(z)=
    \frac{1}{4\pi N_c\alpha'^2}
    \exp\left(-\frac{4}{5}\phi(z)\right).
    \label{alpha_dilaton}
\end{equation}

We need to modelize the dilaton in order to obtain a sensible running of $\alpha_s$. As consequence, let us introduce the Double-Dilaton Soft Wall (DDSW) model: The main idea is to consider two AdS spaces, each with a different dilaton profile, $\phi(z)$ and $-\phi(z)$. This choice allows vector and axial-vector mesons to be described with different backgrounds, while also introducing chiral symmetry breaking. More precisely, we consider the product space $AdS\times AdS'$, associated with the left- and right-handed sectors of the theory. By restricting the model to its diagonal submanifold $x=x'$ (where $x$ and $x'$ are coordinates in $AdS$ and $AdS'$, respectively), we obtain an effective five-dimensional description. The corresponding dilaton profile is
\begin{equation}
    \phi_{\Delta}(z)=
    \log\left[2\cosh\left(\lambda^2(z^2+k)\right)\right],
    \label{double_dilaton}
\end{equation}
where $\lambda$ sets the energy scale and $k$ is an integration constant normalized to $1$ GeV$^2$. Using Eq.~(\ref{alpha_dilaton}), and identifying $Q\sim 1/z$, the DDSW model leads to the following expression for the running coupling:
\begin{equation}
\label{eqn:parametrization}
    \frac{\alpha_s(Q)}{\pi}
    =
    \frac{a}{\cosh^{4/5}\left[b(Q^2+1)\right]},
\end{equation}
where $a$ and $b$ are parameters to be determined from experimental data. This expression provides an infrared fixed point, but does not reproduce the perturbative running at high energies. To improve this behaviour, we include large-$N_c$ corrections, which lead to
\begin{equation}
    \frac{\alpha_s(Q)}{\pi}
    =
    c\sum_{g=0}^{n-1}
    \left[
    \frac{a}{\cosh^{4/5}\left[b(Q^2+1)\right]}
    \right]^g,
    \label{eqn:largeN}
\end{equation}
where $c$ is a normalization constant and $n$ controls the order of the corrections. The parameters are fixed by fitting the low-energy experimental data and imposing a smooth matching to the perturbative QCD running at a scale $Q_0$.

\section{Holographic Running of $\alpha_s$}
\label{Results}

We now study the running of $\alpha_s$ obtained from the DDSW model \cite{CancioMasjuan} and its comparison with experimental data. Using Eq.~(\ref{eqn:parametrization}) we first fit the low-energy data for the effective strong coupling $\alpha_{g_1}(Q)/\pi$ from JLab experiments \cite{Deur}. The parameters are obtained by imposing the infrared fixed-point normalization $\alpha_s(0)/\pi\simeq 1$. The resulting values are
\begin{equation}
    a=1.545\pm0.047,\qquad
    b=1.150\pm0.041~\mathrm{GeV}^{-2},
\end{equation}
with $\chi^2/\mathrm{DOF}=1.45$. Although this parametrization describes the low-energy data, it does not reproduce the perturbative QCD (pQCD) running at high energies.

\begin{figure}[H]
\begin{center}
\includegraphics[scale=0.55]{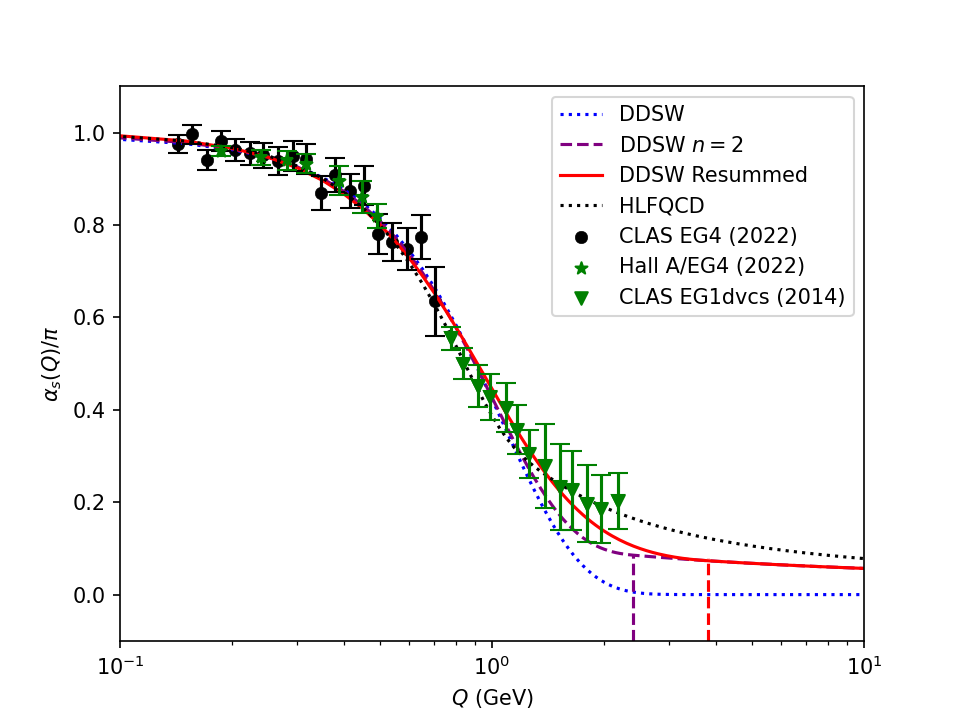}
\caption{Running of $\alpha_s(Q)/\pi$ from the DDSW model. The parametrization from Eq.~(\ref{eqn:parametrization}) is shown as a dotted blue curve. The dashed purple curve is the result including large-$N_c$ corrections for $n=2$, according to Eq.~(\ref{eqn:largeN}), while the red curve corresponds to its resummed expression, Eq.~(\ref{eqn:Resum}). The dotted black curve shows the Holographic Light-Front QCD prediction \cite{Brodsky} and the vertical dashed lines indicate the matching points with pQCD. Red curve has $Q_0=3.79~\mathrm{GeV}$.}
\label{figure:running}
\end{center}
\end{figure}

To improve this behaviour, we include large-$N_c$ corrections through Eq.~(\ref{eqn:largeN}). These corrections can be understood as additional terms in the holographic expansion. In particular, for $n=2$, we obtain
\begin{equation}
    a=18.87\pm0.60,\qquad
    b=1.289\pm0.041~\mathrm{GeV}^{-2},
    \qquad c=0.082,
\end{equation}
with $\chi^2/\mathrm{DOF}=0.99$. The matching with the four-loop pQCD running is performed by requiring continuity of both the coupling and its first derivative at $Q=Q_0$. This gives a matching point at $Q_0=2.39~\mathrm{GeV}$. Moreover, Eq.~(\ref{eqn:largeN}) has the form of a geometric series, which allows us to consider its resummed expression:
\begin{equation}
    \frac{\alpha_s(Q)}{\pi}
    =
    \frac{c}{
    1-a\,\mathrm{sech}^{4/5}\left[b(Q^2+1)\right]
    }.
    \label{eqn:Resum}
\end{equation}
In this case, the fitted parameters are
\begin{equation}
    a=0.962\pm0.001,\qquad
    b=0.297\pm0.007~\mathrm{GeV}^{-2},
    \qquad c=0.070,
\end{equation}
leading to $\chi^2/\mathrm{DOF}=0.93$ and a higher matching point, $Q_0=3.79~\mathrm{GeV}$. As shown in Fig.~\ref{figure:running}, the resummed expression provides a better description of the experimental data, especially in the intermediate-energy region. We also compare our results with the Holographic Light-Front QCD model \cite{Brodsky}. Overall, these results show that the DDSW model, together with large-$N_c$ corrections, provides a way to connect the infrared behaviour of the strong coupling constant with its perturbative running at higher energies.

\section{Pion and Kaon Form Factors}
\label{Pion and Kaon Form Factors}

\begin{figure}[H]
    \centering
    \begin{minipage}[t]{0.48\textwidth}
        \centering
        \includegraphics[width=\linewidth]{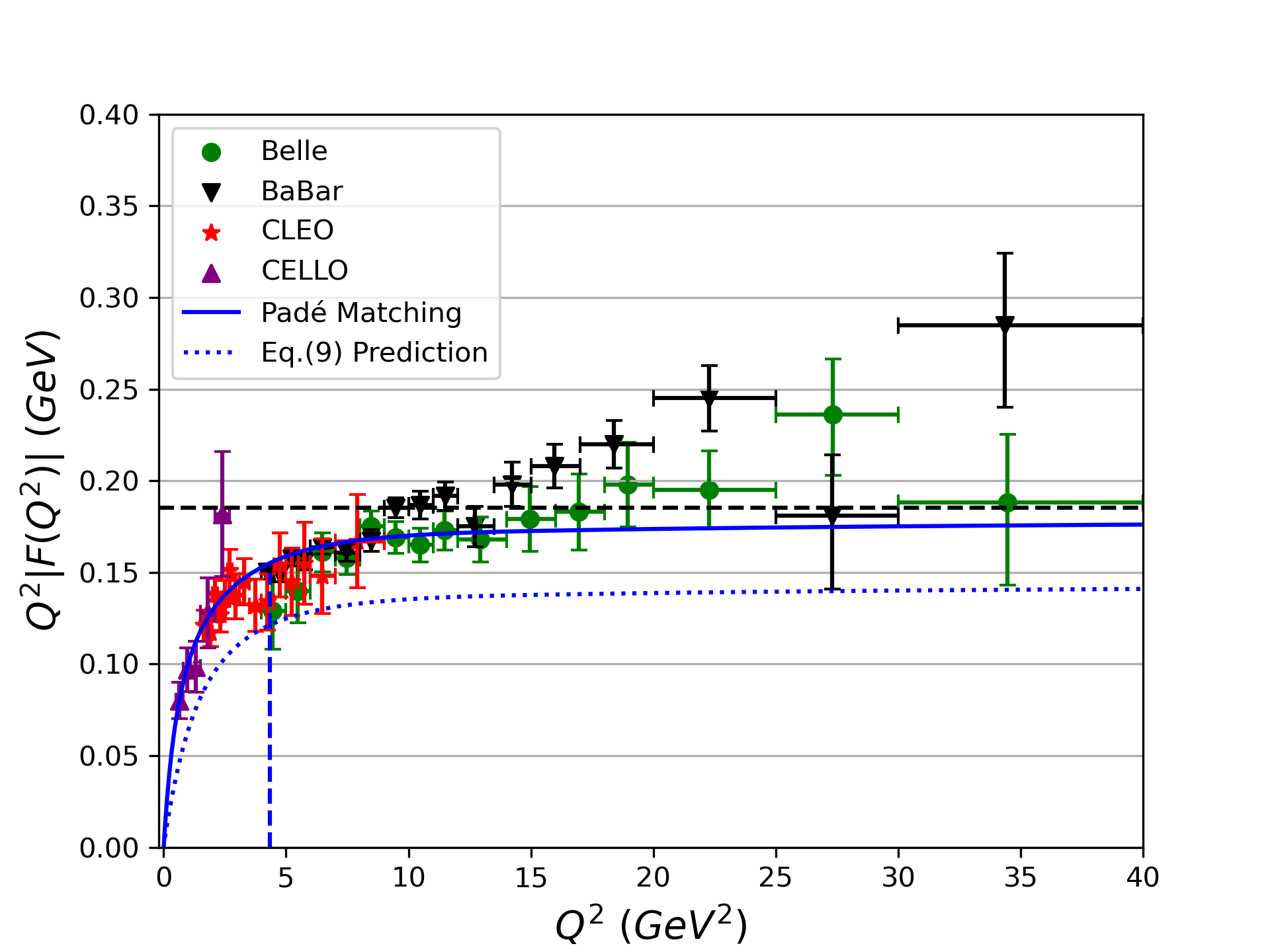}
        \caption{Neutral pion transition form factor. The dashed blue curve represents the direct prediction from Eq.~(\ref{eqn:neutralFFExpansion}), while the solid blue curve shows the result of the matching procedure between the low-energy PA and the high-energy expansion. Experimental data are shown as green dots (Belle \cite{Belle}), black triangles (BaBar \cite{BaBar}), red stars (CLEO \cite{CLEO}) and purple triangles (CELLO \cite{CELLO}).}
        \label{fig:neutralFF}
    \end{minipage}
    \hfill
    \begin{minipage}[t]{0.48\textwidth}
        \centering
        \includegraphics[width=\linewidth]{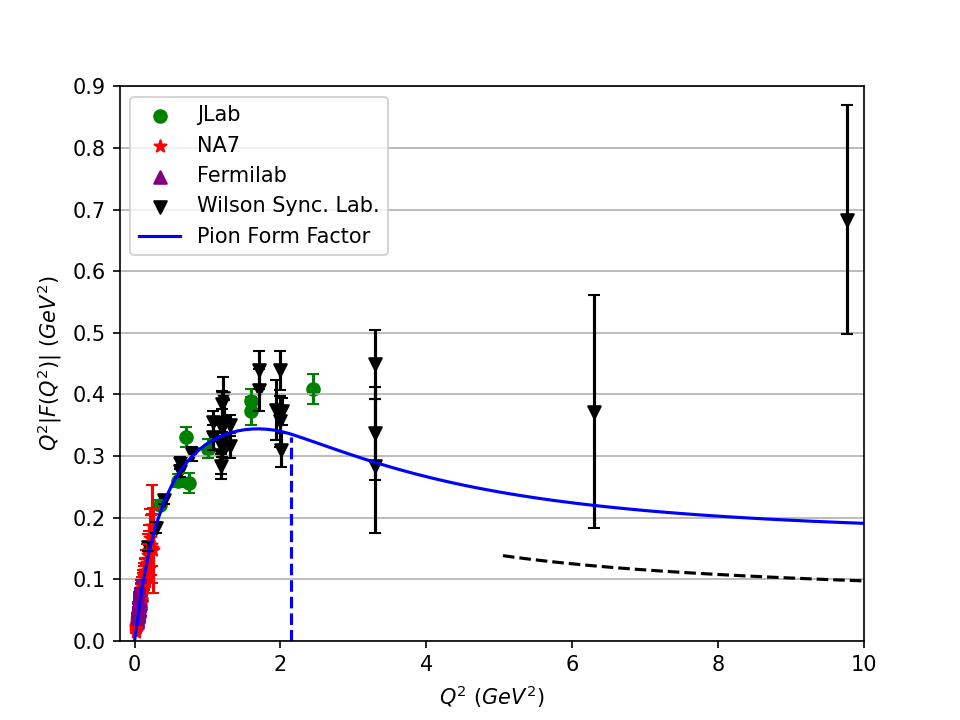}
        \caption{Charged pion electromagnetic form factor. The solid blue curve represents the result of Eq.~(\ref{eqn:chargedFFExpansion}) at high-energies, matched to a low-energy PA. Experimental data are shown as green dots (JLab \cite{JLAB1}, \cite{JLAB2}), red stars (NA7 \cite{NA7}), purple triangles (Fermilab \cite{Dally1}, \cite{Dally2}, \cite{Dally3}) and black triangles (Wilson Synchrotron Lab. \cite{Bebek74}, \cite{Bebek76}, \cite{Bebek78}).}
        \label{fig:chargedFF}
    \end{minipage}
\end{figure}

We now apply the running of $\alpha_s$ obtained previously to the neutral and charged pion form factors. In order to do so, we use the pion distribution amplitude (PDA) formalism \cite{LepageBrodsky}, which allows us to express the form factors as an expansion in powers of the strong coupling constant. As seen in \cite{CancioMasjuan2}, at high-energies the form factors can be written as
\begin{equation}
    Q^2 F_0(Q^2)=
    \frac{\sqrt{2}f_\pi}{3}
    \sum_{n=0}^{\infty}c_n
    \hat{\alpha}_s(Q^2)^{\gamma_n},
    \label{eqn:neutralFFExpansion}
\end{equation}
\begin{equation}
    Q^2 F_\pi(Q^2)=
    8\pi f_\pi^2\hat{\alpha}_s(Q^2)
    \left(
    \sum_{n=0}^{\infty}
    \tilde{c}_n\hat{\alpha}_s(Q^2)^{\gamma_n}
    \right)^2,
    \label{eqn:chargedFFExpansion}
\end{equation}
respectively. Here $f_\pi=0.131$ GeV is the pion decay constant, $\gamma_n$ are the anomalous dimensions and $c_n$, $\tilde{c}_n$ are expansion coefficients. We consider the space-like momentum region, where $Q^2>0$, and use the resummed expression for $\alpha_s$ from Eq.~(\ref{eqn:Resum}) and denoted by $\hat{\alpha}_s(Q^2)$. These expressions recover the expected asymptotic limits when $Q^2\rightarrow\infty$.
For the low-energy region a Padé approximant (PA) will be used, together with the same matching procedure as before to connect with our high-energy expansions.
So for the neutral pion transition form factor we use a $[2, 1]$ approximant, while the coefficients of the high-energy expansion are also fitted to the data. This procedure gives $c_0=3.616\pm0.083$, $c_1=-3.2\pm0.20$ and a matching point $Q_0^2=4.35$ GeV$^2$. The resulting description is shown by the solid blue curve in Fig.~\ref{fig:neutralFF}.
We follow a similar procedure for the charged pion form factor. In this case, the asymptotic limit does not fix the expansion coefficients, so we first determine them using the high-energy experimental data. We obtain $c_0=3.075\pm0.055$ and $c_1=-2.664\pm0.074$. For the low-energy region, we use a $P^4_1$ approximant and impose the same matching conditions as in the neutral case. The resulting matching point is $Q_0^2=2.21$ GeV$^2$, with a normalized $\chi^2/\mathrm{DOF}=1.00$. The final result, shown in Fig.~\ref{fig:chargedFF}, describes the experimental data and presents a maximum at low-energies before decreasing towards the asymptotic behaviour.

These results show that the non-perturbative part of the running coupling can have an important effect on both pion form factors at intermediate energies. In particular, the deviations from the asymptotic predictions suggest that non-perturbative effects are relevant at energy scales usually considered as perturbative energy scales.

Finally, we extend the previous analysis to the charged kaon electromagnetic form factor. Following the same approach used for the charged pion, we combine a low-energy Padé [2, 1] approximant with the high-energy expression obtained from the kaon distribution amplitude. We use the analogous equation to Eq.(\ref{eqn:chargedFFExpansion}) with $f_K=1.19 f_{\pi}$ instead of $f_{\pi}$.

\begin{figure}[H]
\begin{center}
\includegraphics[scale=0.55]{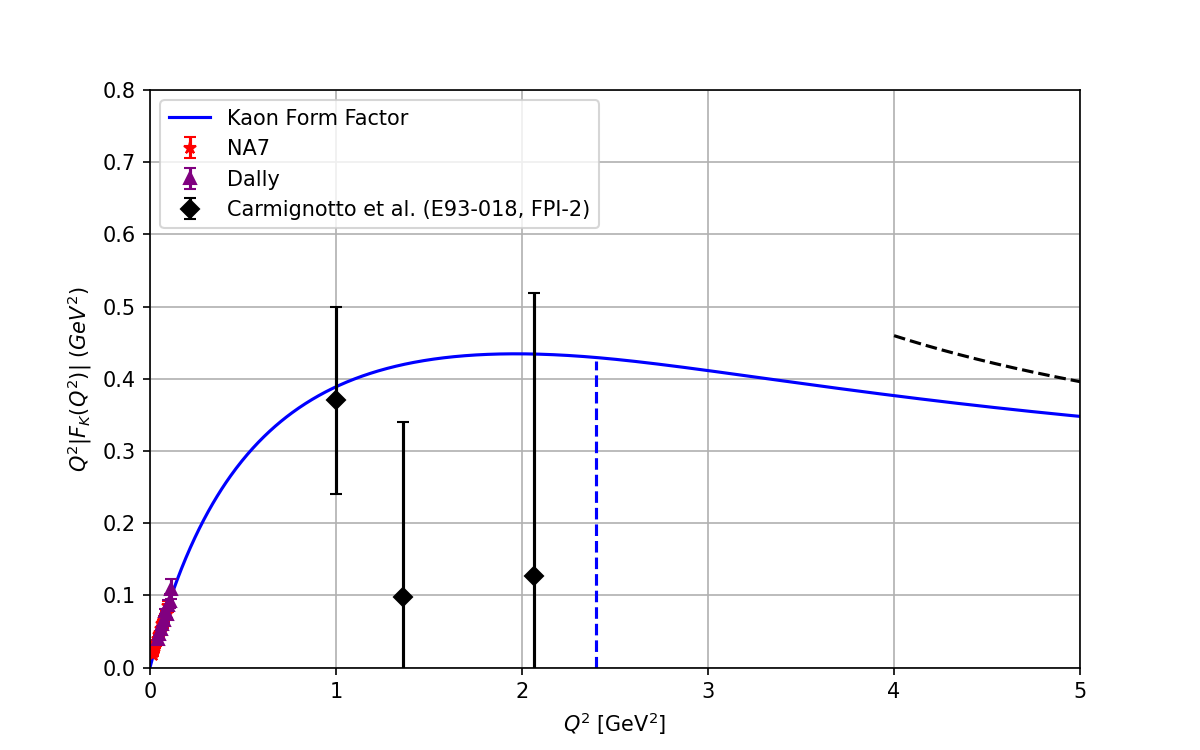}
\caption{Kaon form factor.  The solid blue
curve shows the result of the matching pro-
cedure. Experimental data corresponds to purple triangles (CERN \cite{Amendolia}), red triangles (FermiLab \cite{Dally}) and black dots (FermiLab \cite{Carmignotto}).}
\label{fig:kaonFF}
\end{center}
\end{figure}

We impose the form factor should be $0$ at $Q^2=0$ which means the condition $c_0=-c_1\hat{\alpha}_s(0)^{\gamma_1}$. The parameters of the Padé are determined through a constrained fit to the low-energy experimental data. We also impose two matching conditions, continuity and differentiability, which gives us $Q_0^2=2.40$ GeV$^2$ and $c_1=-2.34$ with a tolerance of $10^{-14}$. The resulting form factor is shown in Fig.~\ref{fig:kaonFF} with a normalized $\chi^2=0.68$. As in the charged pion case, the low-energy Padé approximant presents a maximum and connects smoothly with the high-energy prediction. The resulting curve shows a similar behaviour to the charged pion form factor, suggesting that the same approach can also be applied to the kaon sector, as well a similar matching point ($Q^2=2.21$ GeV$^2$ vs $Q^2=2.40$ GeV$^2$, respectively), meaning the same conclusion as in the charged pion case is valid: non-perturbative physics is still relevant at these energy scales.

\section{Conclusions}
\label{Conclusion}

In this work, we have presented a holographic model to describe the running of $\alpha_s$ at all energy scales. Using the Double-Dilaton Soft Wall model and including large-$N_c$ corrections, we have obtained a smooth connection between the infrared fixed-point at low-energies and the perturbative QCD running at high energies.

We have also explored the application of this running coupling to the neutral and charged pion form factors, obtaining a description of the available experimental data through a matching procedure between low- and high-energy regions. Finally, we have extended this analysis to the charged kaon form factor, finding results with a behaviour similar to that of the charged pion. These results show the potential of the DDSW model for studying the phenomenology of light mesons within holographic QCD.

\section*{Acknowledgements}
Our work has been supported by the Ministry of Science and Innovation (MICINN) under grant
PID2023-146142NB-I00, and through the State Research Agency under the Severo Ochoa Cen-
tres of Excellence Programme 2025–2029 (CEX2024-001441-S). IFAE is partially funded by
the CERCA program of the Generalitat de Catalunya.

\bibliography{QCDEX2026}

\end{document}